\documentclass{article}

\usepackage[dblblindworkshop, final]{neurips_2026}
\workshoptitle{AI-Native Academia: Authorship, Peer Review, and Conference Governance under AI}

\usepackage[utf8]{inputenc}
\usepackage[T1]{fontenc}
\usepackage{hyperref}
\usepackage{url}
\usepackage{booktabs}
\usepackage{amsfonts}
\usepackage{nicefrac}
\usepackage{microtype}
\usepackage{xcolor}
\usepackage{graphicx}
\usepackage{tikz}
\usetikzlibrary{arrows.meta,positioning,fit,shapes.misc}
\usepackage{listings}
\usepackage{enumitem}

\definecolor{llmmaroon}{HTML}{5A0E1A}
\definecolor{jsonstring}{HTML}{A31515}
\definecolor{jsonliteral}{HTML}{0000FF}
\lstdefinelanguage{json}{
  morestring=[b]",
  morekeywords={true,false,null},
  sensitive=false
}
\lstdefinestyle{jsonstyle}{
  language=json,
  basicstyle=\ttfamily\footnotesize,
  breaklines=true,
  frame=single,
  columns=fullflexible,
  showstringspaces=false,
  keywordstyle=\color{jsonliteral}\bfseries,
  stringstyle=\color{jsonstring}
}
\newcommand{\ingestor}{\texttt{peasant}}
\newcommand{\commons}{\texttt{village}}
\newcommand{\apicontracts}{\texttt{schema}}

\newcommand{\runinhead}[1]{\par\noindent\textbf{#1}\ }
\newcounter{challenge}
\renewcommand{\thechallenge}{C\arabic{challenge}}
\newcommand{\challenge}[2]{\refstepcounter{challenge}\runinhead{\thechallenge: #2.}\label{chal:#1}}
\newcommand{\challengeref}[1]{\ref{chal:#1}}
\newcommand{\challengetableref}[1]{\ref*{chal:#1}}

\title{What if We All Just Submit the Transcripts? Provenance and Auditability for AI-Native Research Processes}

\author{%
  David Huu Pham\\
  PaDComp, Simon Fraser University\\
  \texttt{dhpham@sfu.ca}
  \And
  Vitor H. A. Welzel\\
  PaDComp, Simon Fraser University\\
  \texttt{vhd1@sfu.ca}
  \And
  Patrick Zhao\\
  PaDComp, Simon Fraser University\\
  \texttt{patrick\_zhao@sfu.ca}
  \And
  Matthew Liu\\
  Simon Fraser University\\
  \texttt{mla436@sfu.ca}
  \And
  Ananya Singh\\
  PaDComp, Simon Fraser University\\
  \texttt{ananyaxsingh8@gmail.com}
  \And
  Yogya Agrawal\\
  Simon Fraser University\\
  \texttt{yaa21@sfu.ca}
  \And
  Nicholas Vincent\\
  PaDComp, Simon Fraser University\\
  \texttt{nvincent@sfu.ca}
}

\begin{document}

\maketitle

\begin{abstract}
Venues often require authors and reviewers to \emph{disclose} their use of large language models. However, disclosure is not granular, unauditable, and carries no evidence.
What if instead, \emph{all researchers submitted all of their AI transcripts involved in their research process?}
We take the disclosure of LLMs and coding agents to its logical conclusion, explore what it takes to support a stronger norm of \emph{complete transcript submission}, and implement a working proof-of-concept to enable this --- however, for adoption at conference scale, major challenges arise, and things are not as simple as submitting a \texttt{transcripts.zip}.
The main challenges encountered were \emph{safety, evidence, traceability and auditability, data governance,} and \emph{contract stability}. We also describe the design choices that our software system made to solve these challenges, and discuss how it enables enforceable AI-use policies, reviewer accountability, and confidential review-time disclosure.
The system has three parts.
\ingestor{} is a local-first CLI that harvests coding-agent sessions from five harnesses (Claude Code, Codex, OpenCode, Cursor, and Strike) into a common transcript format, binds them to detected git commits, redacts them, and lets the researcher annotate and review them locally before crossing any network boundaries.
\commons{} is a data commons that stores published transcripts as encrypted, content-addressed, immutable blobs under an append-only governance audit log, with Creative Commons licensing, private-by-default visibility, and collective-scoped sharing designed for maintainers of open-contribution projects.
\apicontracts{} is the versioned data model that both sides use and allows for scalable, maintainable usage in any downstream custom applications through API specifications defined in OpenAPI format, with Go and TypeScript bindings generated and kept in parity by tests.
\end{abstract}

\section{Introduction}

LLMs and coding agents are becoming active participants in the research process, not merely its objects.
Authors may use them to survey and reproduce other works, and may also write much of their code now using coding agents. Reviewers may also use these AI tools in summarizing and critiquing papers.
Venues have responded with \emph{disclosure} policies~\citep{icml2023llmpolicy,neurips2025llmpolicy,acm2023authorship,nature2023tools}: a statement that AI was used, sometimes with a description of how.
These disclosure statements are a self-report, and given the current social norms in academia, honest self-reporting is sometimes punished with negative consequences.
Self-reporting is also unstructured, making it difficult to compare across submissions.
This increases ambiguity for reviewers, later readers, and third-party researchers who are trying to reproduce results.
From recent investigations, detection of AI-modified text at scale~\citep{liang2024monitoring} suggests that the norm is being violated, and it does not tell us \emph{what happened} in any specific case (or to what extent).

This paper takes the disclosure norm to its logical end and asks:
\emph{what if every researcher and reviewer submitted every AI transcript involved in the research process?}
Coding agent harnesses already write complete and structured session logs to disk---every prompt, tool call, diff---so the raw material exists.
What is missing is infrastructure that makes transcripts \emph{safe} to publish (raw transcripts may contain secrets, paths, and personal data), \emph{meaningful} as evidence (a pile of JSONL is not useful unless sessions, observed models, annotations, and git commits can be interpreted together), \emph{governable} as contributed data (contributors need control over visibility, collective sharing, Creative Commons terms, deletion requests, revocation, and opt-out), and \emph{stable} across many users and tools (old clients and new servers must still exchange data through a shared contract).

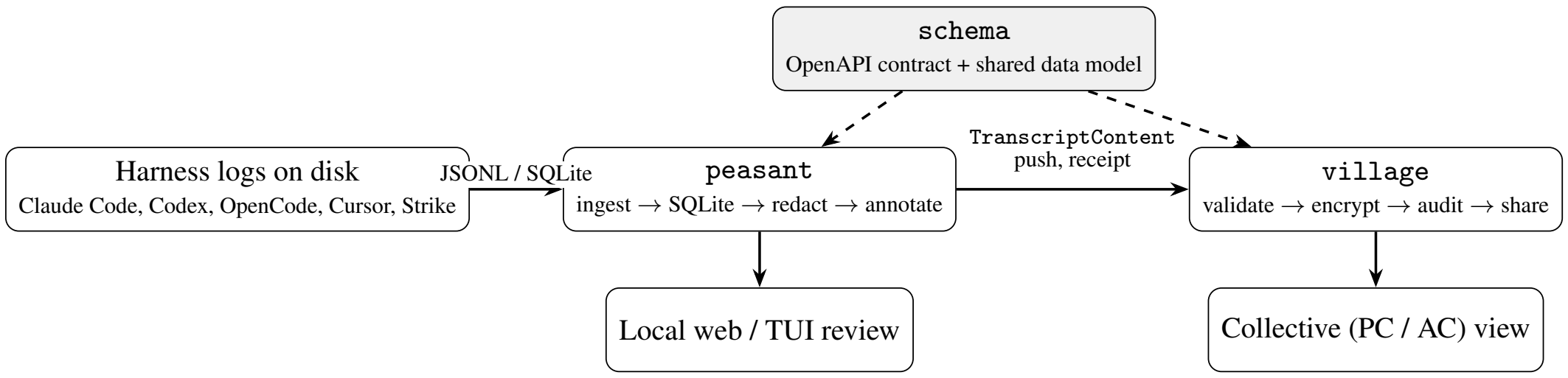
\begin{figure}[htp]
  \centering
  \resizebox{\textwidth}{!}{%
  \begin{tikzpicture}[
    node distance=6mm and 10mm,
    box/.style={draw,rounded corners,align=center,minimum height=9mm,inner sep=4pt,font=\small},
    contract/.style={box,fill=gray!12},
    arr/.style={-{Stealth[length=2mm]},thick},
    lbl/.style={font=\scriptsize,fill=white,inner sep=1pt,align=center}
  ]
    \node[box] (harness) {Harness logs on disk\\{\scriptsize Claude Code, Codex, OpenCode, Cursor, Strike}};
    \node[box,right=of harness] (ingestor) {\ingestor{}\\{\scriptsize ingest $\to$ SQLite $\to$ redact $\to$ annotate}};
    \node[box,right=25mm of ingestor] (commons) {\commons{}\\{\scriptsize validate $\to$ encrypt $\to$ audit $\to$ share}};
    \node[contract,above=of ingestor,xshift=22mm] (apicontracts) {\apicontracts{}\\{\scriptsize OpenAPI contract + shared data model}};
    \node[box,below=of ingestor] (local) {Local web / TUI review};
    \node[box,below=of commons] (pc) {Collective (PC / AC) view};
    \draw[arr] (harness) -- node[lbl,above]{JSONL / SQLite} (ingestor);
    \draw[arr] (ingestor) -- node[lbl,above=4pt]{\texttt{TranscriptContent}\\[-1pt]push, receipt} (commons);
    \draw[arr,dashed] (apicontracts) -- (ingestor);
    \draw[arr,dashed] (apicontracts) -- (commons);
    \draw[arr] (ingestor) -- (local);
    \draw[arr] (commons) -- (pc);
  \end{tikzpicture}}
  \caption{End-to-end data path for complete transcript submission. Harness logs stay local while \ingestor{} ingests them into a common transcript format for review, redaction, and annotation. \apicontracts{} supplies the shared OpenAPI contract pinned by both \ingestor{} and \commons{}. \commons{} validates, encrypts, audits, and shares the resulting transcript copy with venue or collective readers; dashed edges show compile-time contract pins.}
  \label{fig:arch}
\end{figure}

We implement this policy ourselves \footnote{Transcripts here: \url{https://village.peasantlabs.org/collectives/bc114d04-3dcb-45a9-9665-39d32a1f674c}}, and we present an open-source system that addresses each of these problems using three independently versioned, publicly released repositories:

\begin{itemize}[leftmargin=1.5em,itemsep=2pt]
  \item \textbf{\ingestor{}} (\S\ref{sec:ingestor}) \footnote{\url{https://github.com/peasant-labs/peasant}}: a local-first capture and review tool that makes raw AI-agent logs safer and more meaningful before publication. It ingests sessions from multiple harnesses---particularly Claude Code, Codex, OpenCode, and Cursor---into a common transcript format. This makes downstream consumption easier by turning the $M \times N$ harness-consumer adapter problem into an $M + N$ problem. It also enables safer sharing through redaction of keys and basic personally identifiable information (PII); keeps the data meaningful through rich metadata, linking git commits to the coding agent session that produced them; and supports turn-level annotations for review and automated analysis.
  \item \textbf{\commons{}} (\S\ref{sec:commons}) \footnote{\url{https://github.com/peasant-labs/village}}: a governed data commons that provides the data governance layer for published transcripts, and provides the AI native platform for transcript submission while preserving the data autonomy of its users. It treats sharing as a controlled contribution: any published transcripts are private by default, where contributors decide which collectives to contribute to, and under what licenses (unlicensed, or under a chosen Creative Commons license). Deletion requests, data sharing revocation, and opt-out are built into the system rather than left as an afterthought. All sharing actions are also stored in durable audit records.
  \item \textbf{\apicontracts{}} (\S\ref{sec:apicontracts}) \footnote{\url{https://github.com/peasant-labs/schema}}: versioned OpenAPI specifications, contracts, and data models for each of the endpoints in \ingestor{} and \commons{}. This provides semantic stability, preserves the shared meaning across transcript data, and allows for scalable reuse across many users and tools. It versions the local \ingestor{} endpoints, the \commons{} API, and their interoperation endpoints, so independent clients and custom UIs can exchange and validate transcript data consistently. There are language bindings for Golang and TypeScript, precisely generated from the OpenAPI specifications to allow easy maintenance and cross-language supo.
\end{itemize}

Our contributions are (i) a concrete articulation, from experience, of the infrastructure challenges behind a ``submit the transcripts'' norm (\S\ref{sec:challenges}); (ii) a working open-source architecture that turns local AI-session logs into private-by-default, redacted, artifact-linked transcript evidence using a stable OpenAPI contract (\S\ref{sec:system}); and (iii) an analysis of how such evidence can move venue policy from unverifiable self-report to auditable author and reviewer disclosure (\S\ref{sec:policy}).

\section{Challenges}
\label{sec:challenges}

While trying to publish our own transcripts, we observed five distinct groups of problems.
\S\ref{sec:system} shows how the system answers them, and Table~\ref{tab:reqs} gives the mapping.

\challenge{safe-publication}{Safe publication}
Agent logs are free text, shell output, stack traces, and file dumps.
Secrets, home directories, collaborator identifiers, and unreleased dataset paths can appear anywhere.
Detection is pattern-based and incomplete; over-redaction also destroys the evidentiary value of a transcript.
Safety is temporal too: redaction rules improve, so a transcript redacted under an old rule set may not satisfy current policy.
The challenge is to keep review local by default, redact before a copy leaves the machine, and refuse unsafe protection downgrades rather than publish with only a warning.

\challenge{meaningful-evidence}{Meaningful evidence}
A pile of raw JSONL or SQLite rows is not useful evidence unless readers and tools can interpret it.
Harnesses represent sessions differently, and there is no common standard for turns, tool calls, thinking blocks, child sessions, or agent roles.
Researchers also switch harnesses mid-project, while venues, dashboards, reviewers, and analysis tools need one stable record to consume.
The challenge is to turn the $M \times N$ harness-consumer adapter problem into an $M + N$ boundary while preserving the structures that make transcripts meaningful: roles, typed parts, tool use, subagents, observed model evidence, and annotations.

\challenge{artifact-traceability}{Traceability and auditability}
A coding-agent transcript is meaningful only if it can be related to the paper, repository, pull request, issue, or commit that it affected.
That requires project grouping across clones, worktrees, forks, and renamed remotes without exposing local paths, hostnames, or institution-specific filesystem structure.
It also requires stable commit-session associations across re-ingestion, branches, worktrees, and rewritten history.
A detector can associate a commit with a session using evidence such as author identity and time, but that does not prove that the session produced, caused, or authored the commit.
The challenge is to keep association as durable evidence while leaving attribution to later human or agent claims with provenance.

\challenge{data-governance}{Data governance}
Transcript publication or contribution is a conscious governance decision.
Contributors and collectives must decide who can see a transcript, which collective receives it, and which license or Creative Commons terms apply.
Those choices are not totally ordered: CC-BY-SA and CC-BY-NC are incomparable, and a Creative Commons grant cannot be revoked for recipients who already received the work and follow its terms~\citep{ccbysa}.
Contributors still need later controls, including deletion requests, sharing revocation, and opt-out from future contribution.
The challenge is to make private visibility, standard redaction, and no imposed license the low-friction defaults while recording consent and later governance events with enough durability for audit.

\challenge{contract-stability}{Contract stability}
At venue scale, old clients and new servers must exchange evidence without silently changing its meaning.
Authors may run months-old binaries against a current server, or the reverse.
If the documented format and the enforced format drift, or if a retired version is edited after publication, evidence collected in one year can be unreadable or reinterpreted the next.
Optional evidence fields, such as per-turn model observations, must be negotiated rather than silently dropped.

\begin{table}[t]
  \centering\small
  \caption{Challenges and the mechanisms that answer them.}
  \label{tab:reqs}
  \begin{tabular}{@{}llp{7.2cm}@{}}
    \toprule
    Challenge & Component & Mechanism \\
    \midrule
    \challengetableref{safe-publication}. Safe publication & \ingestor{} & Local review, current-rule ingest and upload redaction, explicit publication consent, and fail-closed protection decisions \\
    \midrule
    \challengetableref{meaningful-evidence}. Meaningful evidence & \ingestor{}, \apicontracts{} & Common transcript format that preserves sessions, turns, typed parts, tool calls, subagents, observed-model evidence, and annotations; adapter design reduces harness-consumer integration from $M \times N$ to $M + N$ \\
    \midrule
    \challengetableref{artifact-traceability}. Traceability and attribution & \ingestor{}, \apicontracts{} & Project grouping from git remotes and path fallback; durable commit-session associations kept separate from attribution annotations; child subagent sessions remain attached to the same traceability context \\
    \midrule
    \challengetableref{data-governance}. Data governance & \commons{}, \ingestor{}, \apicontracts{} & Private-by-default sharing, contributor and collective consent, Creative Commons choices, deletion requests, sharing revocation, opt-out, and audit events with known actors \\
    \midrule
    \challengetableref{contract-stability}. Contract stability & \apicontracts{}, \commons{} & Versioned OpenAPI contract and shared data model for local and server endpoints; served and enforced schema alignment; immutable retired formats; compatibility negotiation for optional evidence fields \\
    \bottomrule
  \end{tabular}
\end{table}

\section{System}
\label{sec:system}

Figure~\ref{fig:arch} shows the data path.
The contract defines the wire; \ingestor{} produces it; \commons{} validates, stores, and serves it; a shared transcript viewer renders the same payload in both the local dashboard and the public commons.

\subsection{\ingestor{}: local-first capture, redaction, and review}
\label{sec:ingestor}

\runinhead{Ingest (\challengeref{meaningful-evidence}).}
The ingest layer turns harness-specific logs into a common transcript format rather than asking each downstream consumer to understand each harness.
Adapters cover Claude Code (per-project JSONL, with subagent transcripts discovered under \texttt{\{project\}/\{uuid\}/subagents/}), Codex (\texttt{rollout-*.jsonl}), OpenCode (SQLite), Cursor, and Strike; Gemini CLI and Antigravity are declared but not yet ingested.
This is the $M + N$ boundary: each new harness needs one adapter into the common format, and each new viewer, venue workflow, or analysis tool can consume that format instead of every harness format.
The common format preserves the turn-based and hierarchical structure of agent sessions: turns have roles such as \texttt{user}, \texttt{assistant}, \texttt{tool}, and \texttt{system}, and each turn is broken into typed parts such as \texttt{text}, \texttt{tool\_use}, \texttt{tool\_result}, and \texttt{thinking}.
This transformation does not replace the original transcript. \ingestor{} keeps the harness transcript as source evidence, then materializes a shared-format copy in which roles and parts can be reclassified when that better reflects the session: for example, context injected by a harness and mislabeled as user text can be represented separately from text the user actually wrote.

\runinhead{Traceability for git commits and subagents (\challengeref{artifact-traceability}).}
\ingestor{} records commit-session associations separately from attribution claims.
\texttt{session\_commits} is a mutable projection replaced on re-ingest; \texttt{session\_commit\_associations} is a durable identity ledger with one opaque ID per (session, detected commit hash), never rewritten.
Annotations can target an association directly, and the pipeline invariant is that ingest \emph{never} auto-mints annotations from source facts: a detected commit-session association is data, while a claim that the session produced, caused, or should be credited for the commit is a human or agent annotation with provenance.
\ingestor{} also groups sessions under a project so transcript bundles can be related to an open-source or otherwise git-tracked effort.
A project is determined from the git remote when one exists, and from the filesystem path as a fallback when no remote is available.
This gives contribution review and archival a project-level unit without asking the user to label each session manually.
Nested subagent sessions remain linked to their parent sessions, so delegated agent work stays attached to the same traceability context.

\runinhead{Fail-closed redaction (\challengeref{safe-publication}).}
Agent logs can contain secrets, local paths, collaborator identifiers, and other personal data.
Publication therefore cannot rely on a stale or weak redaction decision.
We use \emph{fail-closed} to mean that, if the system cannot prove that a requested safety condition is satisfied, it stops or denies the request instead of proceeding in a weaker or guessed state.
\ingestor{} redacts at ingest, so local review starts from a safer copy, and redacts again at upload with the current rules, so later rule fixes apply to future publication.
If a requested protection is weaker than the supported publication policy, the request is raised to the safer level and reported; if the request is unknown or unsafe, publication is refused.
Each push also reports the redaction rule version and scope, and states that redaction is not complete proof of safety.

\runinhead{Review and annotation (\challengeref{safe-publication}, \challengeref{meaningful-evidence}).}
Before publication, \ingestor{} gives researchers local review surfaces for browsing sessions, inspecting commit-session associations, searching transcript content, and editing annotations.
Annotations are part of the evidence model rather than comments on the side: they can target turns, typed parts, or commit-session associations, and they follow an ISO/IEC 11179 value-domain model for annotation values.
Annotators are recorded as \texttt{human}, \texttt{agent}, or \texttt{rule}; non-human annotators also carry provenance fields that state the method, function, and version that produced the annotation.
This makes transcripts usable for reviewer-side analysis and later automated study while keeping machine-produced labels distinguishable from a reviewer's own judgments.

\runinhead{Publication (\challengeref{safe-publication}, \challengeref{data-governance}).}
Publication is a consented transfer, not an automatic side effect of ingest.
Before upload, \ingestor{} negotiates the shared contract with \commons{}, applies current redaction, and sends only transcript content that is not already present for the target account and visibility state.
Public or collective sharing requires an explicit choice; non-interactive runs must carry explicit automation consent.
The server response is a publication receipt, and \ingestor{} preserves it locally as the authority for the transcript URL, visibility, content hash, and applied operation.
Repeated runs use the receipt and content address to skip duplicate publication, so retries and approved automation do not fragment one evidence object into many.

\subsection{\commons{}: a governed commons for transcripts}
\label{sec:commons}

\commons{} is the governed data commons for transcript copies that owners decide to push up after ingestion through \ingestor{}.
It stores published copies for durability and duplication, so transcripts can remain available if a local copy is deleted and can be accessed across machines by the same contributor or shared within a team.
It also indexes metadata for discovery and sharing, and applies governance decisions as part of the core data model: who can see a transcript, which collective can receive it, which licenses or Creative Commons terms apply---and also records any future deletion requests, sharing revocations, and opt-outs.

\runinhead{Storage and encryption (\challengeref{safe-publication}, \challengeref{data-governance}).}
\commons{} separates transcript bodies from the metadata needed to govern them.
Bodies are stored as encrypted, immutable, content-addressed objects; governance and discovery use an indexed metadata layer with owner, visibility, collective, license, receipt, and content-hash fields.
This lets a venue govern access, record consent, and find eligible transcripts without making transcript bodies visible to the operator.
When content changes, \commons{} records a new immutable body and receipt instead of rewriting the old evidence.
Integrity checks bind the receipt to the stored content, so later pulls can verify that the body is the one that was published.

\runinhead{Governance and access control (\challengeref{data-governance}).}
\commons{} separates pushing a transcript copy from publishing it.
An owner can push a transcript for private storage, cross-machine access, or team sharing without making it public.
Publishing is a later governance decision: the owner may make the transcript public, contribute it to a collective such as a team, lab, or program committee, or keep it private with limited link sharing.
Visibility remains a closed state machine, with only \texttt{private}, \texttt{shared}, and \texttt{public} states, so exposure changes are explicit rather than inferred.
These controls are designed to make the safe path low-friction: users can share useful evidence without turning privacy and access control into a separate compliance workflow.
Governance records also cover access after publication: downloads and pulls are audit events, not invisible reads.
Attribution is fail-closed: the audit writer refuses to create an event unless a concrete actor is set, because a guessed actor would be fabricated evidence.

\runinhead{Licensing (\challengeref{data-governance}).}
Licensing is part of governance rather than metadata attached after the fact.
A contributor may leave a transcript unlicensed or choose from supported Creative Commons terms, and a collective can require its own terms before accepting contributions.
These choices are made at specific moments: nothing is licensed retroactively, and joining or contributing to a collective is consent to that collective's terms.
Because Creative Commons grants cannot be revoked for recipients who already received the work and follow its terms~\citep{ccbysa}, \commons{} separates license state from distribution and governance state.
A contributor can later request deletion, revoke sharing, or opt out of future contribution, but the system does not pretend that earlier license grants disappeared.

\subsection{\apicontracts{}: the contract as a leaf module}
\label{sec:apicontracts}

\apicontracts{} is the shared OpenAPI contract and data model for the local \ingestor{} API, the \commons{} API, and the endpoints that connect them.
It is a leaf module rather than a product: it does not own a server, client, or CLI, so other tools can depend on the transcript model without importing either application.
This is what gives transcript data shared meaning across the system and makes reuse practical for independent clients, custom UIs, and venue workflows.
Go and TypeScript bindings are generated from the OpenAPI specification, which keeps cross-language clients maintainable as the contract evolves.
The module also includes an export layer to the EveryEvalEver metadata schema~\citep{batznerEveryEvalEver2026a}, so transcript records can interoperate with an external evaluation-metadata ecosystem rather than remaining specific to \ingestor{} and \commons{}.

\runinhead{Data model with first-class provenance and auditability (\challengeref{meaningful-evidence}, \challengeref{data-governance}).}
Session data can quickly turn into a tangled log dump, but our data model carefully structures and maintains the dump, transforming it into an evidence model.
The data model captures session structure, turn order, roles, typed turn parts, tool use, and parent-child hierarchical relationships between an agent and its subagents, so delegated subagent work can be traced back to its origin, and doesn't get lost.
The data model also captures which model was observed per turn, because a session-level model label cannot explain a run that changes models mid-session.
When the session runs inside a Git repo, the data model also records the Git context and durable commit-session associations while keeping those associations separate from attribution claims.
It captures redaction state, including the applied level, rule version, and content hash at redaction time, so stale protection can be detected.
It also captures the publication receipt: the applied visibility, content address, and operation identity that make the published transcript auditable.
These concepts are carried in a self-describing \texttt{TranscriptContent} envelope rather than raw harness JSONL.

\runinhead{Versioning (\challengeref{meaningful-evidence}, \challengeref{data-governance}).}
At venue scale, old clients and new servers must not silently reinterpret or drop evidence.
\apicontracts{} treats compatibility as part of the publication policy.
Breaking changes require a contract version bump, and retired contracts remain immutable so archived transcripts can still be read under the rules that produced them.
Optional evidence fields, such as per-turn observed model data, are introduced through negotiated content capabilities: a client and server agree on support before the field is required, transformed, or omitted.
Go and TypeScript bindings are generated from the same OpenAPI specification, so local review tools, server endpoints, and independent clients use one shared contract.
The result is explicit compatibility negotiation instead of silent evidence loss.

\section{Discussion}
\label{sec:discussion}

\subsection{Design choices for scholarly evidence}
\label{sec:decisions}

Several choices in \S\ref{sec:system} would be unusual in a generic logging product.
We make the argument for each explicitly, because they are what distinguish transcript \emph{evidence} from transcript \emph{storage}.

\runinhead{Unified and machine-readable metadata.}
A disclosure statement may state ``we used GPT 5.6 Sol'' or ``we used Claude Opus 5,'' but this provides little evidence for an audit.
Transcripts provide the rich machine-readable metadata required for understanding author processes: which model produced each turn; which session is associated with which artifact, which redaction policy ran; which visibility and license choices were applied.
The same principle applies to policy enforcement: any venue accepting transcripts from any harness must have a way to transform those heterogeneous transcripts into one evidence format, and a way to validate their submitted data.
Defining a public OpenAPI contract allows the use the same contract on any clients, as well as in production servers, and it unifies the validation of publication requests and shared transcript payloads.

\runinhead{Association before attribution.}
A detected commit-session association is evidence from ingest, not proof of causation or authorship.
It can say that a session and a commit were associated under defined detection rules, but not prove that a particular session produced a particular commit commit or ``deserves credit'' for it.
Stronger attribution claims belong in human or agent annotations, with provenance that says who or what made the claim and how.

\runinhead{Sane defaults are safe.}
The default path must preserve safety when a user is busy, uninterested, or running approved automation.
Redaction therefore refuses unsafe protection downgrades: a tool that cannot honor the requested protection must stop, not proceed at a weaker level with a warning.
Licensing follows the same rule for consent: an unset license stays unlicensed, because a fallback license would manufacture a legal grant the author never made.
Publication receipts make automation safe by turning exact replays into no-ops, so repeated runs cannot inflate or fragment the evidence record.

\subsection{Implications for publication infrastructure and policy}
\label{sec:policy}

\runinhead{Machine-readable policy enforcement.}
With this system a venue's AI policy can move from ``authors must disclose'' to ``authors must publish, to the venue's collective, the redacted sessions that touched the submitted artifact, licensed CC-BY-4.0 or more permissive.''
Submission clauses become mechanically enforceable by default, where sharing to each venue's collective creates an auditable governance record. The collective's license is stored, and tracking the LLM's involvement for each submitted artifact can be done through the metadata linking commits to their coding agent sessions. The model used per-turn is also observed evidence that is recorded.
This system provides the infrastructure that allows for a sane vision of an AI native future for academia.

\runinhead{Reviewer accountability without deanonymization.}
A reviewer runs \ingestor{} against the sessions in which they used an agent on a manuscript, and shares them to a collective owned by the program chairs with visibility \texttt{shared}.
Authors cannot see the share (404-by-omission), the AC can, and the audit records that the reviewer published it.
Redaction removes the manuscript's identifying paths.
Annotations created by the reviewer's agent carry \texttt{agent} provenance and are distinguishable from the reviewer's own \texttt{human} judgments.
This gives venue organizers the ability to audit AI-assisted reviews after the fact, providing accountability without a public-disclosure mechanism that would chill reviewing.

\runinhead{Confidentiality under audit.}
The system's threat model places the server outside the trust boundary for bodies (envelope encryption with per-write keys) and inside it only for metadata.
A venue can therefore host a \commons{} instance, or use a hosted one, without the operator being able to read a reviewer's transcript.

\runinhead{Scale.}
At venue scale, the main requirement is to separate cheap governance queries from expensive body access.
Cold publication uploads new content-addressed bodies, while unchanged transcripts reuse receipts and hashes.
Discovery reads indexed metadata, and transcript bodies are fetched only after authorization.

\runinhead{Corpus.}
Public, CC-licensed transcripts accumulated this way form a dataset of real research-process agent use that, unlike existing chat corpora~\citep{zhao2024wildchat,zheng2024lmsyschat}, is bound to code and papers and annotated with provenance.
Datasheets~\citep{gebru2021datasheets} for such a corpus can be derived from the governance audit rather than written after the fact.

\section{Related work}

\runinhead{Disclosure policies and their limits.}
Venue LLM policies~\citep{icml2023llmpolicy,neurips2025llmpolicy,acm2023authorship,nature2023tools} are the norm we aim to make enforceable; measurement of AI-modified review text~\citep{liang2024monitoring} shows the norm is not self-enforcing.
Reproducibility programs~\citep{peng2011reproducible,pineau2021improving} and documentation artifacts such as model cards and datasheets~\citep{mitchell2019modelcards,gebru2021datasheets} establish that structured, checkable disclosure changes behavior where free text does not; a systematic review of NeurIPS Datasets \& Benchmarks submissions~\citep{wuSystematicReviewNeurips2024} found provenance claims vague or untraceable even where datasheets were adopted.
Our system applies the same lesson to AI-use disclosure: the artifact, not the statement, is the unit of compliance.

\runinhead{Provenance standards.}
W3C PROV~\citep{missierW3CPROVFamily2013,moreau2013provdm,mcguinness2013provo,moreauRationalePROV2015a} defines provenance as the agents, entities, and activities involved in producing a thing; PAV~\citep{ciccaresePAVOntologyProvenance2013} and P-Plan~\citep{garijoAugmentingPROVPlans2012} refine authorship, versioning, and plan/execution.
REPRODUCE-ME~\citep{samuelEndtoendProvenanceRepresentation2022} and CWLProv~\citep{khanCWLProv2019} record end-to-end provenance of computational workflows, but in both the acting agent is the engine or the scientist, not an LLM whose per-turn identity must itself be evidenced.
Our wire types are deliberately not an ontology: they are the concrete, versioned record from which a PROV graph (session as \texttt{Activity}, human and agent as \texttt{Agent}s with qualified roles, commit as \texttt{Entity} via the association ledger) can be derived, and the annotation model's \texttt{Provenance} on non-human annotators is the seam where that mapping attaches.
The Web Annotation model~\citep{sandersonWebAnnotationData2017} informs our target/body/annotator split.

\runinhead{Conversation corpora and agent traces.}
Recent work on agent-native research artifacts frames AI agents as participants in research rather than only objects of study~\citep{liuLastHumanWrittenPaper2026}.
WildChat~\citep{zhao2024wildchat} and LMSYS-Chat-1M~\citep{zheng2024lmsyschat} collect conversations at scale, and ShareLM~\citep{don-yehiyaShareLMCollectionPlugin2025} supports donated human-model chats, but without artifact binding, contributor licensing, or withdrawal; the Data Provenance Initiative~\citep{longpreDataProvenanceInitiative2023} audits licensing of training corpora at whole-dataset granularity.
Studies of programmer--model interaction~\citep{barke2023grounded} rely on instrumented sessions of the kind \ingestor{} makes routine.
We are not aware of a prior public corpus of coding-agent transcripts that is bound to associated commits, licensed per transcript by the contributor, and withdrawable.

\runinhead{Data documentation and annotation process standards.}
ISO/IEC 5259~\citep{iso5259} names roles, tools, and review steps for labelling processes but supplies no machine-readable form and no non-human annotator; DDI-CDI~\citep{ddiallianceDDICrossDomainIntegration2025} offers datum-level process description with a first-class machine agent.
Our annotation registry adopts the ISO/IEC 11179 value-domain vocabulary and an explicit \texttt{human}/\texttt{agent}/\texttt{rule} annotator kind to fill that gap for transcript labelling.
FAIR principles~\citep{wilkinson2016fair} motivate the content-addressed, licensed, versioned-contract design.

\section{Limitations}

Redaction is best-effort, but this is always reported with a disclaimer that states its incompleteness. Determined readers of a long transcript may re-identify a project.
This risk is sharper for git evidence: even if the system redacts secrets, access keys, email addresses, and some git remotes, one real commit hash that remains in a transcript can identify the repository and, by extension, the user.
More generally, a transcript is a direct log of programs running on a user's machine, so perfect anonymization is not a realistic promise.

Only five harnesses are supported right now, and chat-only usage (a web UI, not through a harness) leaves no local log and is invisible to this system.
The observed model-per-turn evidence is only as honest as the harness that wrote it.
The audit log's legal weight depends on operator custody of the actor identity.
The system has not yet been exercised at venue scale.
Finally, the norm we advocate has costs---time, exposure, and perhaps a chilling effect on harness use for exploratory use, for fear of appearing ignorant---that this system lowers but does not remove.
Authors may also resist submitting transcripts because the records expose their research process in a machine-readable form.
That creates a genuine trade-off: transparency makes AI use more auditable, but public transcript data can enter later LLM pre-training mixes and may help automate or replace parts of the work it documents.

\section{Conclusion}

With this system, we show that ``submit the transcripts'' is feasible with the right supporting infrastructure.
It requires local-first capture bound to artifacts, redaction that refuses rather than degrades, evidence rather than inference about models, consent before publicity, irrevocable licenses, audit events with known actors, and a contract that cannot drift.
We have built each of these and released them as \ingestor{}, \commons{}, and \apicontracts{}.
The remaining work is not technical but institutional: a venue willing to write the policy the infrastructure can now enforce.

\section*{LLM Assistance Disclosure}

To prove the efficacy and feasibility of our system, we made extensive use of LLM coding agents, to the point where the system and all of its repos were produced almost entirely by LLM coding agents. We mainly used \texttt{sonnet-4.5} and \texttt{sonnet-5}; \texttt{opus-4.5}, \texttt{opus-4.6}, \texttt{opus-4.8}, \texttt{opus-5}; and \texttt{fable-5} running in Claude Code. We also used \texttt{gpt-5.5} and \texttt{gpt-5.6-\{luna,terra,sol\}} running in Codex and OpenCode. Although coding agents wrote most of the code and most of the tests, verification of the system still required much manual human work. The initial draft of this manuscript was written entirely by \texttt{fable-5}, refined by \texttt{gpt-5.5}, then further refined by human authorship. This was done to further test the limits of our system. We release all available transcripts related to the development of the software system and the writing of this manuscript to a collective on the \commons{} \footnote{\url{https://village.peasantlabs.org/collectives/bc114d04-3dcb-45a9-9665-39d32a1f674c}}.

\bibliographystyle{plainnat}
\bibliography{refs}

\appendix
\section{Reproducibility and artifact availability}
To preserve double-blind review, the submitted version withholds repository links and full transcript corpora that would identify the authors through organization names, account names, commit metadata, local paths, private remotes, or project-specific context.
The code spans multiple active repositories, and the transcript archive is too large to anonymize safely for initial review: the local database is about 9 GiB, and the raw transcript sync directory is about 17 GiB.
Almost all of those records are work on the authors' own system, so full review-time release would create a high risk of deanonymization and would make manual verification of all redactions untenable.
The software artifacts are intended for public Apache-2.0 release after the anonymity requirement lifts.
During review, this appendix gives OpenAPI contract and viewer examples for inspecting the data model, rather than the full identifying code and transcript corpus.

\section{OpenAPI contract excerpts}
\label{app:openapi-contracts}

\begin{figure}[!htp]
  \centering
  \includegraphics[height=0.9\textheight,keepaspectratio]{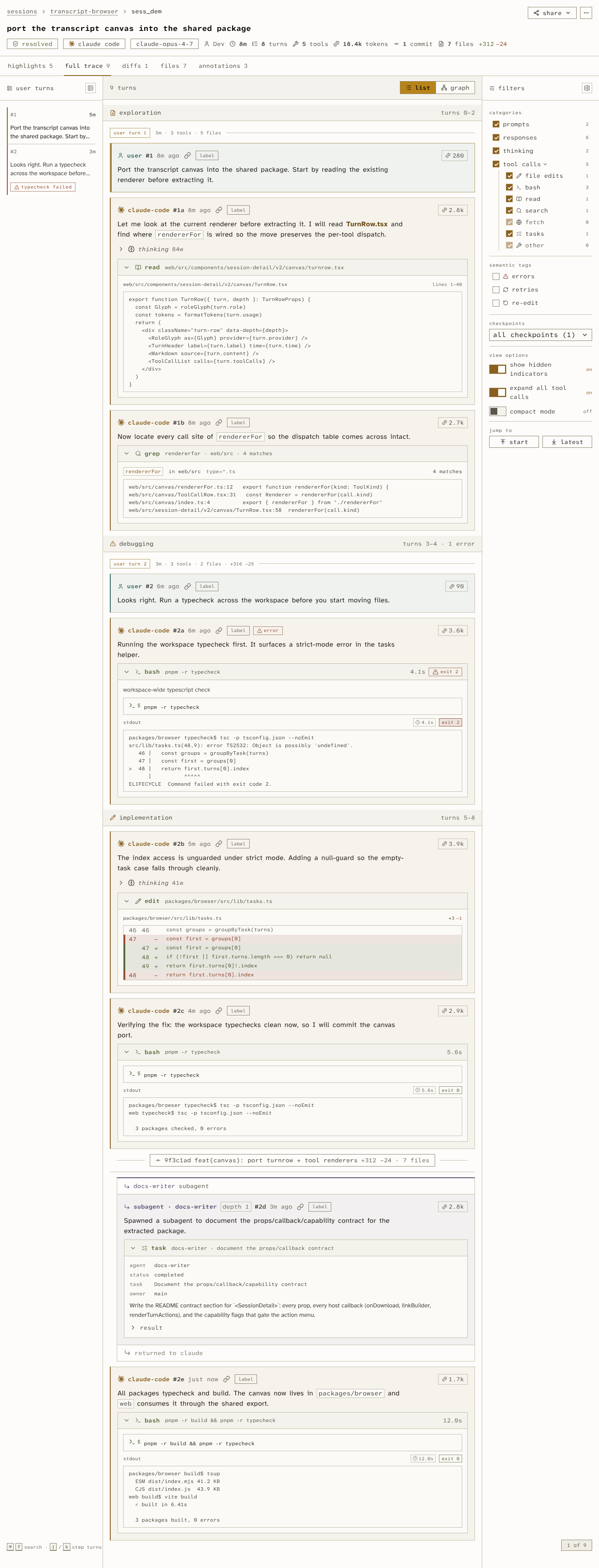}
  \caption{Full-length rendered transcript body for the demo session \texttt{sess\_dem}. The source screenshot contains the whole trace canvas, including user and assistant turns, expanded tool calls, observed-model evidence, and delegated subagent work; it is scaled to fit the appendix page.}
  \label{fig:app-rendered-demo-transcript}
\end{figure}

The generated contracts are too large to include in full in the PDF, so Listings~\ref{lst:app-openapi-version}--\ref{lst:app-openapi-local} show representative JSON excerpts from the review-anonymized API surface.
The anonymous artifact names used here are \ingestor{} for the local transcript tool, \commons{} for the publication service, and \apicontracts{} for the shared contract package.
Figure~\ref{fig:app-rendered-demo-transcript} gives the rendered viewer context for the metadata examples that follow the contract excerpts.

\newpage

\begin{lstlisting}[caption={\commons{} API contract-version negotiation excerpt.},label={lst:app-openapi-version}]
{
  "paths": {
    "/api/v1/schema/version": {
      "get": {
        "tags": ["schema"],
        "description": "Advertise the annotation schema version plus push and pull contract windows and the deployment-specific content-capability set.",
        "operationId": "getSchemaVersion",
        "responses": {
          "200": {
            "description": "OK",
            "content": {
              "application/json": {
                "schema": {
                  "$ref": "#/components/schemas/ApicontractsSchemaVersionResponse"
                }
              }
            }
          }
        }
      }
    }
  },
  "components": {
    "schemas": {
      "ApicontractsSchemaVersionResponse": {
        "type": "object",
        "required": [
          "annotationSchemaVersion",
          "supportedTargetKinds",
          "supportedTypeIds",
          "pushContractVersion",
          "minPushContractVersion"
        ],
        "properties": {
          "pushContractVersion": { "type": "string" },
          "minPushContractVersion": { "type": "string" },
          "pullContractVersion": { "type": "string" },
          "minPullContractVersion": { "type": "string" },
          "contentCapabilities": {
            "type": "array",
            "items": { "type": "string" }
          }
        }
      }
    }
  }
}
\end{lstlisting}

\newpage

\begin{lstlisting}[caption={Standalone publish-request JSON Schema excerpt shared by \ingestor{} and \commons{}.},label={lst:app-openapi-publish}]
{
  "$id": "urn:ingestor:publish-request:0.13.0",
  "$schema": "https://json-schema.org/draft/2020-12/schema",
  "title": "Publish Request Schema",
  "description": "JSON Schema for ingestor push PublishRequest wire format, extracted from the commons-api OpenAPI spec.",
  "type": "object",
  "required": ["contentHash", "model"],
  "properties": {
    "contentHash": {
      "$ref": "#/$defs/ApicontractsTranscriptContentHash"
    },
    "entries": {
      "type": "array",
      "items": {
        "$ref": "#/$defs/ApicontractsAuthoritativeSessionEntry"
      }
    },
    "git": {
      "$ref": "#/$defs/ApicontractsAuthoritativeGitContext"
    },
    "identity": {
      "$ref": "#/$defs/ApicontractsAuthoritativeSessionIdentity"
    },
    "model": {
      "$ref": "#/$defs/ApicontractsAuthoritativeModelInfo"
    },
    "project": {
      "$ref": "#/$defs/ApicontractsAuthoritativeProjectContext"
    },
    "visibilityIntent": {
      "$ref": "#/$defs/ApicontractsVisibilityIntent"
    }
  }
}
\end{lstlisting}

\newpage

\begin{lstlisting}[caption={\ingestor{} local dashboard session-detail endpoint excerpt.},label={lst:app-openapi-local}]
{
  "paths": {
    "/api/v1/sessions/{id}": {
      "get": {
        "tags": ["sessions"],
        "description": "Get session detail by ID.",
        "operationId": "getSession",
        "parameters": [
          {
            "name": "id",
            "in": "path",
            "required": true,
            "schema": { "type": "string" }
          }
        ],
        "responses": {
          "200": {
            "description": "OK",
            "content": {
              "application/json": {
                "schema": {
                  "$ref": "#/components/schemas/ApicontractsSessionDetailPayload"
                }
              }
            }
          }
        }
      }
    }
  }
}
\end{lstlisting}

\newpage

\section{\apicontracts{} metadata structure}
\label{app:schema-metadata}

Listings~\ref{lst:app-transcript-metadata}--\ref{lst:app-governance-metadata} unpack the metadata shown in Figure~\ref{fig:app-rendered-demo-transcript} as a worked example.
The demo session, \texttt{sess\_dem}, records a coding-agent task titled ``Port the transcript canvas into the shared package.''
The \texttt{viewerDisplayOverlay} object contains view-model or editorial demo data rather than canonical publication fields.

\newpage

\begin{lstlisting}[caption={Transcript and turn evidence metadata in the shared transcript viewer demo.},label={lst:app-transcript-metadata}]
{
  "contractVersion": "<publish-contract-version>",
  "kind": "session_detail",
  "sessionDetail": {
    "id": "sess_dem",
    "harness": "claude-code",
    "project": "transcript-browser",
    "model": "anthropic/claude-fable-5",
    "outcome": "resolved",
    "totalTokens": 18400,
    "tokensIn": 12200,
    "tokensOut": 6200,
    "turnCount": 8,
    "toolCallCount": 5,
    "turns": [
      {
        "index": 0,
        "role": "user",
        "content": "Port the transcript canvas into the shared package...",
        "timestamp": "2026-06-17T09:12:00Z",
        "depth": 0
      },
      {
        "index": 1,
        "role": "assistant",
        "observedModel": "anthropic/claude-fable-5",
        "toolCalls": [
          {
            "id": "t1a",
            "name": "Read",
            "toolKind": "read",
            "filePath": "web/src/components/session-detail/v2/canvas/TurnRow.tsx"
          }
        ]
      },
      {
        "index": 4,
        "role": "assistant",
        "observedModel": "anthropic/claude-opus-4-8",
        "toolCalls": [
          {
            "id": "t4a",
            "name": "Bash",
            "toolKind": "execute",
            "exitCode": 2,
            "isError": true
          }
        ]
      },
      {
        "index": 7,
        "role": "assistant",
        "depth": 1,
        "agentName": "docs-writer",
        "observedModel": "anthropic/claude-opus-4-8",
        "toolCalls": [{ "id": "t7a", "name": "Task", "toolKind": "other" }]
      }
    ]
  }
}
\end{lstlisting}

\newpage

\begin{lstlisting}[caption={Traceability, redaction, and publication metadata for the same example.},label={lst:app-traceability-metadata}]
{
  "demoCompatibilityInput": {
    "gitContext": {
      "branch": "lift/transcript-canvas",
      "commits": [
        {
          "hash": "9f3c1ad",
          "message": "feat(canvas): port TurnRow + tool renderers",
          "authorName": "Dev",
          "timestamp": "2026-06-17T09:18:30Z",
          "filesChanged": 7,
          "insertions": 312,
          "deletions": 24
        }
      ]
    },
    "adapterDerived": {
      "commitAnchorTurn": 6
    }
  },
  "publicationShape": {
    "project": {
      "name": "transcript-browser",
      "hash": "<project-hash>",
      "filePath": "<local-path-before-redaction>"
    },
    "git": {
      "associations": [
        {
          "id": "assoc_demo_9f3c1ad",
          "observedCommitHash": "9f3c1ad"
        }
      ]
    },
    "redaction": {
      "applied": true,
      "level": "standard",
      "rule_set_version": "<redaction-ruleset>",
      "redacted_at_ms": 1781697600000,
      "content_hash_at_redact": "<transcript-content-hash>"
    },
    "publishRequest": {
      "contentHash": "<transcript-content-hash>",
      "visibilityIntent": "private",
      "license": "CC-BY-4.0"
    },
    "publishReceipt": {
      "transcriptId": "<commons-transcript-id>",
      "transcriptUrl": "<commons-url>",
      "visibility": "private",
      "contentHash": "<transcript-content-hash>",
      "requestOperationFingerprint": "<publish-operation-fingerprint>"
    }
  }
}
\end{lstlisting}

\newpage

\begin{lstlisting}[caption={Annotation, governance, and compatibility metadata for the same example.},label={lst:app-governance-metadata}]
{
  "viewerDisplayOverlay": {
    "annotations": [
      { "id": "a1", "turn": 4, "type": "error", "label": "pnpm -r typecheck - exit 2" },
      { "id": "a2", "turn": 5, "type": "revert", "label": "tasks.ts edited after a failed run" },
      { "id": "a3", "turn": 7, "type": "subagent", "label": "docs-writer - depth 1" }
    ]
  },
  "persistedAnnotationShape": {
    "targetKind": "entry",
    "targetSessionId": "sess_dem",
    "targetEntryIndex": 4,
    "typeId": "error",
    "value": "typecheck_failed",
    "annotatorKind": "rule",
    "annotatorName": "shared-viewer-demo",
    "provenance": {
      "method": "heuristic",
      "function": "tool-exit-classifier",
      "version": "<classifier-version>"
    }
  },
  "governance": {
    "visibility": "private",
    "license": "CC-BY-4.0"
  },
  "compatibility": {
    "pushContractVersion": "<server-current>",
    "minPushContractVersion": "<server-minimum>",
    "contentCapabilities": ["observed_model_v1"]
  }
}
\end{lstlisting}

\newpage

\section*{NeurIPS Paper Checklist}

\begin{enumerate}

\item {\bf Claims}
    \item[] Question: Do the main claims made in the abstract and introduction accurately reflect the paper's contributions and scope?
    \item[] Answer: \answerYes{}
    \item[] Justification: The abstract and introduction state the main contribution: infrastructure for complete AI transcript submission, including local capture, redaction, governance, artifact traceability, and contract stability. The limitations section states the main scope limits.
    \item[] Guidelines:
    \begin{itemize}
        \item The answer \answerNA{} means that the abstract and introduction do not include the claims made in the paper.
        \item The abstract and/or introduction should clearly state the claims made, including the contributions made in the paper and important assumptions and limitations. A \answerNo{} or \answerNA{} answer to this question will not be perceived well by the reviewers. 
        \item The claims made should match theoretical and experimental results, and reflect how much the results can be expected to generalize to other settings. 
        \item It is fine to include aspirational goals as motivation as long as it is clear that these goals are not attained by the paper. 
    \end{itemize}

\item {\bf Limitations}
    \item[] Question: Does the paper discuss the limitations of the work performed by the authors?
    \item[] Answer: \answerYes{}
    \item[] Justification: The paper has a separate Limitations section. It discusses best-effort redaction, harness coverage, model-observation trust, audit-log custody, lack of venue-scale evaluation, and possible costs to researchers.
    \item[] Guidelines:
    \begin{itemize}
        \item The answer \answerNA{} means that the paper has no limitation while the answer \answerNo{} means that the paper has limitations, but those are not discussed in the paper. 
        \item The authors are encouraged to create a separate ``Limitations'' section in their paper.
        \item The paper should point out any strong assumptions and how robust the results are to violations of these assumptions (e.g., independence assumptions, noiseless settings, model well-specification, asymptotic approximations only holding locally). The authors should reflect on how these assumptions might be violated in practice and what the implications would be.
        \item The authors should reflect on the scope of the claims made, e.g., if the approach was only tested on a few datasets or with a few runs. In general, empirical results often depend on implicit assumptions, which should be articulated.
        \item The authors should reflect on the factors that influence the performance of the approach. For example, a facial recognition algorithm may perform poorly when image resolution is low or images are taken in low lighting. Or a speech-to-text system might not be used reliably to provide closed captions for online lectures because it fails to handle technical jargon.
        \item The authors should discuss the computational efficiency of the proposed algorithms and how they scale with dataset size.
        \item If applicable, the authors should discuss possible limitations of their approach to address problems of privacy and fairness.
        \item While the authors might fear that complete honesty about limitations might be used by reviewers as grounds for rejection, a worse outcome might be that reviewers discover limitations that aren't acknowledged in the paper. The authors should use their best judgment and recognize that individual actions in favor of transparency play an important role in developing norms that preserve the integrity of the community. Reviewers will be specifically instructed to not penalize honesty concerning limitations.
    \end{itemize}

\item {\bf Theory assumptions and proofs}
    \item[] Question: For each theoretical result, does the paper provide the full set of assumptions and a complete (and correct) proof?
    \item[] Answer: \answerNA{}
    \item[] Justification: The paper does not present theoretical results, theorems, or formal proofs.
    \item[] Guidelines:
    \begin{itemize}
        \item The answer \answerNA{} means that the paper does not include theoretical results. 
        \item All the theorems, formulas, and proofs in the paper should be numbered and cross-referenced.
        \item All assumptions should be clearly stated or referenced in the statement of any theorems.
        \item The proofs can either appear in the main paper or the supplemental material, but if they appear in the supplemental material, the authors are encouraged to provide a short proof sketch to provide intuition. 
        \item Inversely, any informal proof provided in the core of the paper should be complemented by formal proofs provided in appendix or supplemental material.
        \item Theorems and Lemmas that the proof relies upon should be properly referenced. 
    \end{itemize}

    \item {\bf Experimental result reproducibility}
    \item[] Question: Does the paper fully disclose all the information needed to reproduce the main experimental results of the paper to the extent that it affects the main claims and/or conclusions of the paper (regardless of whether the code and data are provided or not)?
    \item[] Answer: \answerNA{}
    \item[] Justification: The paper reports a systems artifact and design rationale, not experimental results that require reproduction through a training or evaluation protocol.
    \item[] Guidelines:
    \begin{itemize}
        \item The answer \answerNA{} means that the paper does not include experiments.
        \item If the paper includes experiments, a \answerNo{} answer to this question will not be perceived well by the reviewers: Making the paper reproducible is important, regardless of whether the code and data are provided or not.
        \item If the contribution is a dataset and\slash or model, the authors should describe the steps taken to make their results reproducible or verifiable. 
        \item Depending on the contribution, reproducibility can be accomplished in various ways. For example, if the contribution is a novel architecture, describing the architecture fully might suffice, or if the contribution is a specific model and empirical evaluation, it may be necessary to either make it possible for others to replicate the model with the same dataset, or provide access to the model. In general. releasing code and data is often one good way to accomplish this, but reproducibility can also be provided via detailed instructions for how to replicate the results, access to a hosted model (e.g., in the case of a large language model), releasing of a model checkpoint, or other means that are appropriate to the research performed.
        \item While NeurIPS does not require releasing code, the conference does require all submissions to provide some reasonable avenue for reproducibility, which may depend on the nature of the contribution. For example
        \begin{enumerate}
            \item If the contribution is primarily a new algorithm, the paper should make it clear how to reproduce that algorithm.
            \item If the contribution is primarily a new model architecture, the paper should describe the architecture clearly and fully.
            \item If the contribution is a new model (e.g., a large language model), then there should either be a way to access this model for reproducing the results or a way to reproduce the model (e.g., with an open-source dataset or instructions for how to construct the dataset).
            \item We recognize that reproducibility may be tricky in some cases, in which case authors are welcome to describe the particular way they provide for reproducibility. In the case of closed-source models, it may be that access to the model is limited in some way (e.g., to registered users), but it should be possible for other researchers to have some path to reproducing or verifying the results.
        \end{enumerate}
    \end{itemize}

\item {\bf Open access to data and code}
    \item[] Question: Does the paper provide open access to the data and code, with sufficient instructions to faithfully reproduce the main experimental results, as described in supplemental material?
    \item[] Answer: \answerNo{}
    \item[] Justification: The paper introduces software artifacts and transcript data, but the initial review version does not include open code links or the full transcript corpus. The code spans multiple active repositories, and the transcript archive is too large to anonymize safely for double-blind review: the local database is about 9 GiB, and the raw transcript sync directory is about 17 GiB. Almost all of those records concern the authors' own system, so they carry high deanonymization risk through organization names, account names, commit metadata, local paths, private remotes, and project-specific context. Manual verification of redactions at that scale is untenable before initial submission. The appendix gives \apicontracts{} and viewer examples; de-anonymized repositories and appropriately reviewed transcripts are intended for release after the anonymity requirement lifts.
    \item[] Guidelines:
    \begin{itemize}
        \item The answer \answerNA{} means that paper does not include experiments requiring code.
        \item Please see the NeurIPS code and data submission guidelines (\url{https://neurips.cc/public/guides/CodeSubmissionPolicy}) for more details.
        \item While we encourage the release of code and data, we understand that this might not be possible, so \answerNo{} is an acceptable answer. Papers cannot be rejected simply for not including code, unless this is central to the contribution (e.g., for a new open-source benchmark).
        \item The instructions should contain the exact command and environment needed to run to reproduce the results. See the NeurIPS code and data submission guidelines (\url{https://neurips.cc/public/guides/CodeSubmissionPolicy}) for more details.
        \item The authors should provide instructions on data access and preparation, including how to access the raw data, preprocessed data, intermediate data, and generated data, etc.
        \item The authors should provide scripts to reproduce all experimental results for the new proposed method and baselines. If only a subset of experiments are reproducible, they should state which ones are omitted from the script and why.
        \item At submission time, to preserve anonymity, the authors should release anonymized versions (if applicable).
        \item Providing as much information as possible in supplemental material (appended to the paper) is recommended, but including URLs to data and code is permitted.
    \end{itemize}

\item {\bf Experimental setting/details}
    \item[] Question: Does the paper specify all the training and test details (e.g., data splits, hyperparameters, how they were chosen, type of optimizer) necessary to understand the results?
    \item[] Answer: \answerNA{}
    \item[] Justification: The paper does not include model training, train/test splits, hyperparameter selection, or evaluation runs.
    \item[] Guidelines:
    \begin{itemize}
        \item The answer \answerNA{} means that the paper does not include experiments.
        \item The experimental setting should be presented in the core of the paper to a level of detail that is necessary to appreciate the results and make sense of them.
        \item The full details can be provided either with the code, in appendix, or as supplemental material.
    \end{itemize}

\item {\bf Experiment statistical significance}
    \item[] Question: Does the paper report error bars suitably and correctly defined or other appropriate information about the statistical significance of the experiments?
    \item[] Answer: \answerNA{}
    \item[] Justification: The paper does not report statistical experimental results, so error bars and significance tests are not applicable.
    \item[] Guidelines:
    \begin{itemize}
        \item The answer \answerNA{} means that the paper does not include experiments.
        \item The authors should answer \answerYes{} if the results are accompanied by error bars, confidence intervals, or statistical significance tests, at least for the experiments that support the main claims of the paper.
        \item The factors of variability that the error bars are capturing should be clearly stated (for example, train/test split, initialization, random drawing of some parameter, or overall run with given experimental conditions).
        \item The method for calculating the error bars should be explained (closed form formula, call to a library function, bootstrap, etc.)
        \item The assumptions made should be given (e.g., Normally distributed errors).
        \item It should be clear whether the error bar is the standard deviation or the standard error of the mean.
        \item It is OK to report 1-sigma error bars, but one should state it. The authors should preferably report a 2-sigma error bar than state that they have a 96\% CI, if the hypothesis of Normality of errors is not verified.
        \item For asymmetric distributions, the authors should be careful not to show in tables or figures symmetric error bars that would yield results that are out of range (e.g., negative error rates).
        \item If error bars are reported in tables or plots, the authors should explain in the text how they were calculated and reference the corresponding figures or tables in the text.
    \end{itemize}

\item {\bf Experiments compute resources}
    \item[] Question: For each experiment, does the paper provide sufficient information on the computer resources (type of compute workers, memory, time of execution) needed to reproduce the experiments?
    \item[] Answer: \answerNA{}
    \item[] Justification: The paper does not report compute-bound experiments. It describes software infrastructure and governance design, not training or benchmark execution.
    \item[] Guidelines:
    \begin{itemize}
        \item The answer \answerNA{} means that the paper does not include experiments.
        \item The paper should indicate the type of compute workers CPU or GPU, internal cluster, or cloud provider, including relevant memory and storage.
        \item The paper should provide the amount of compute required for each of the individual experimental runs as well as estimate the total compute. 
        \item The paper should disclose whether the full research project required more compute than the experiments reported in the paper (e.g., preliminary or failed experiments that didn't make it into the paper). 
    \end{itemize}
    
\item {\bf Code of ethics}
    \item[] Question: Does the research conducted in the paper conform, in every respect, with the NeurIPS Code of Ethics \url{https://neurips.cc/public/EthicsGuidelines}?
    \item[] Answer: \answerYes{}
    \item[] Justification: The work is designed around privacy, consent, auditability, and controlled release of AI transcripts. It does not involve human-subject experiments, and it discusses safeguards for sensitive transcript data.
    \item[] Guidelines:
    \begin{itemize}
        \item The answer \answerNA{} means that the authors have not reviewed the NeurIPS Code of Ethics.
        \item If the authors answer \answerNo, they should explain the special circumstances that require a deviation from the Code of Ethics.
        \item The authors should make sure to preserve anonymity (e.g., if there is a special consideration due to laws or regulations in their jurisdiction).
    \end{itemize}

\item {\bf Broader impacts}
    \item[] Question: Does the paper discuss both potential positive societal impacts and negative societal impacts of the work performed?
    \item[] Answer: \answerYes{}
    \item[] Justification: The Discussion and Limitations sections describe positive impacts for auditable AI-use disclosure and reviewer accountability, and negative risks such as privacy exposure, incomplete redaction, and chilling effects on exploratory work.
    \item[] Guidelines:
    \begin{itemize}
        \item The answer \answerNA{} means that there is no societal impact of the work performed.
        \item If the authors answer \answerNA{} or \answerNo, they should explain why their work has no societal impact or why the paper does not address societal impact.
        \item Examples of negative societal impacts include potential malicious or unintended uses (e.g., disinformation, generating fake profiles, surveillance), fairness considerations (e.g., deployment of technologies that could make decisions that unfairly impact specific groups), privacy considerations, and security considerations.
        \item The conference expects that many papers will be foundational research and not tied to particular applications, let alone deployments. However, if there is a direct path to any negative applications, the authors should point it out. For example, it is legitimate to point out that an improvement in the quality of generative models could be used to generate Deepfakes for disinformation. On the other hand, it is not needed to point out that a generic algorithm for optimizing neural networks could enable people to train models that generate Deepfakes faster.
        \item The authors should consider possible harms that could arise when the technology is being used as intended and functioning correctly, harms that could arise when the technology is being used as intended but gives incorrect results, and harms following from (intentional or unintentional) misuse of the technology.
        \item If there are negative societal impacts, the authors could also discuss possible mitigation strategies (e.g., gated release of models, providing defenses in addition to attacks, mechanisms for monitoring misuse, mechanisms to monitor how a system learns from feedback over time, improving the efficiency and accessibility of ML).
    \end{itemize}
    
\item {\bf Safeguards}
    \item[] Question: Does the paper describe safeguards that have been put in place for responsible release of data or models that have a high risk for misuse (e.g., pre-trained language models, image generators, or scraped datasets)?
    \item[] Answer: \answerYes{}
    \item[] Justification: The paper describes safeguards for transcript release, including local-first review, fail-closed redaction, private-by-default visibility, envelope encryption, access control, audit logs, licensing choices, deletion requests, revocation, and opt-out.
    \item[] Guidelines:
    \begin{itemize}
        \item The answer \answerNA{} means that the paper poses no such risks.
        \item Released models that have a high risk for misuse or dual-use should be released with necessary safeguards to allow for controlled use of the model, for example by requiring that users adhere to usage guidelines or restrictions to access the model or implementing safety filters. 
        \item Datasets that have been scraped from the Internet could pose safety risks. The authors should describe how they avoided releasing unsafe images.
        \item We recognize that providing effective safeguards is challenging, and many papers do not require this, but we encourage authors to take this into account and make a best faith effort.
    \end{itemize}

\item {\bf Licenses for existing assets}
    \item[] Question: Are the creators or original owners of assets (e.g., code, data, models), used in the paper, properly credited and are the license and terms of use explicitly mentioned and properly respected?
    \item[] Answer: \answerYes{}
    \item[] Justification: Existing policies, standards, corpora, and related tools are credited through citations. The paper also discusses Creative Commons terms for transcript contribution and Apache-2.0 release of the system repositories.
    \item[] Guidelines:
    \begin{itemize}
        \item The answer \answerNA{} means that the paper does not use existing assets.
        \item The authors should cite the original paper that produced the code package or dataset.
        \item The authors should state which version of the asset is used and, if possible, include a URL.
        \item The name of the license (e.g., CC-BY 4.0) should be included for each asset.
        \item For scraped data from a particular source (e.g., website), the copyright and terms of service of that source should be provided.
        \item If assets are released, the license, copyright information, and terms of use in the package should be provided. For popular datasets, \url{paperswithcode.com/datasets} has curated licenses for some datasets. Their licensing guide can help determine the license of a dataset.
        \item For existing datasets that are re-packaged, both the original license and the license of the derived asset (if it has changed) should be provided.
        \item If this information is not available online, the authors are encouraged to reach out to the asset's creators.
    \end{itemize}

\item {\bf New assets}
    \item[] Question: Are new assets introduced in the paper well documented and is the documentation provided alongside the assets?
    \item[] Answer: \answerYes{}
    \item[] Justification: The paper introduces the \ingestor{}, \commons{}, and \apicontracts{} software artifacts. The appendix describes artifact availability and the paper includes \apicontracts{} and viewer examples that document the transcript metadata structure.
    \item[] Guidelines:
    \begin{itemize}
        \item The answer \answerNA{} means that the paper does not release new assets.
        \item Researchers should communicate the details of the dataset\slash code\slash model as part of their submissions via structured templates. This includes details about training, license, limitations, etc. 
        \item The paper should discuss whether and how consent was obtained from people whose asset is used.
        \item At submission time, remember to anonymize your assets (if applicable). You can either create an anonymized URL or include an anonymized zip file.
    \end{itemize}

\item {\bf Crowdsourcing and research with human subjects}
    \item[] Question: For crowdsourcing experiments and research with human subjects, does the paper include the full text of instructions given to participants and screenshots, if applicable, as well as details about compensation (if any)? 
    \item[] Answer: \answerNA{}
    \item[] Justification: The paper does not report crowdsourcing experiments or research with human subjects.
    \item[] Guidelines:
    \begin{itemize}
        \item The answer \answerNA{} means that the paper does not involve crowdsourcing nor research with human subjects.
        \item Including this information in the supplemental material is fine, but if the main contribution of the paper involves human subjects, then as much detail as possible should be included in the main paper. 
        \item According to the NeurIPS Code of Ethics, workers involved in data collection, curation, or other labor should be paid at least the minimum wage in the country of the data collector. 
    \end{itemize}

\item {\bf Institutional review board (IRB) approvals or equivalent for research with human subjects}
    \item[] Question: Does the paper describe potential risks incurred by study participants, whether such risks were disclosed to the subjects, and whether Institutional Review Board (IRB) approvals (or an equivalent approval/review based on the requirements of your country or institution) were obtained?
    \item[] Answer: \answerNA{}
    \item[] Justification: The paper does not report crowdsourcing experiments or research with human subjects, so IRB or equivalent approval is not applicable.
    \item[] Guidelines:
    \begin{itemize}
        \item The answer \answerNA{} means that the paper does not involve crowdsourcing nor research with human subjects.
        \item Depending on the country in which research is conducted, IRB approval (or equivalent) may be required for any human subjects research. If you obtained IRB approval, you should clearly state this in the paper. 
        \item We recognize that the procedures for this may vary significantly between institutions and locations, and we expect authors to adhere to the NeurIPS Code of Ethics and the guidelines for their institution. 
        \item For initial submissions, do not include any information that would break anonymity (if applicable), such as the institution conducting the review.
    \end{itemize}

\item {\bf Declaration of LLM usage}
    \item[] Question: Does the paper describe the usage of LLMs if it is an important, original, or non-standard component of the core methods in this research? Note that if the LLM is used only for writing, editing, or formatting purposes and does \emph{not} impact the core methodology, scientific rigor, or originality of the research, declaration is not required.
    %this research? 
    \item[] Answer: \answerYes{}
    \item[] Justification: LLMs and coding agents are central to the method and the artifact. The paper describes coding-agent transcript capture throughout. This checklist records that the work itself used the same kind of coding-agent harness sessions that the system is designed to preserve.
    \item[] Guidelines:
    \begin{itemize}
        \item The answer \answerNA{} means that the core method development in this research does not involve LLMs as any important, original, or non-standard components.
        \item Please refer to our LLM policy in the NeurIPS handbook for what should or should not be described.
    \end{itemize}

\end{enumerate}

\end{document}